\documentclass[conference]{IEEEtran}
\IEEEoverridecommandlockouts
\usepackage{cite}
\usepackage{amsmath,amssymb,amsfonts}
\usepackage{algorithmic}
\usepackage{graphicx}
\usepackage{textcomp}
\usepackage{xcolor}
\usepackage{url}
\usepackage{float}
\def\BibTeX{{\rm B\kern-.05em{\sc i\kern-.025em b}\kern-.08em
    T\kern-.1667em\lower.7ex\hbox{E}\kern-.125emX}}
\makeatletter
\newcommand{\linebreakand}{%
  \end{@IEEEauthorhalign}
  \hfill\mbox{}\par\vspace{-2pt}
  \mbox{}\hfill\begin{@IEEEauthorhalign}
}
\makeatother
\begin{document}

\title{LoRA Fine-Tuning of Small Language Models for CWE-Aware
Software Vulnerability Detection: A Comparative Study of Four
Instruction-Tuned Models}

\author{\IEEEauthorblockN{Chamara Vishwajith}
\IEEEauthorblockA{\textit{Dept. of Electrical and Information Engineering} \\
\textit{University of Ruhuna}\\
Galle, Sri Lanka \\
rajapaksha\_rmcv\_e23@engug.ruh.ac.lk}
\and
\IEEEauthorblockN{Viranga Weerabandara}
\IEEEauthorblockA{\textit{Dept. of Electrical and Information Engineering} \\
\textit{University of Ruhuna}\\
Galle, Sri Lanka \\
weerabandara\_hmvu\_e23@engug.ruh.ac.lk}
\linebreakand
\IEEEauthorblockN{Kavindu Rathnayaka}
\IEEEauthorblockA{\textit{Dept. of Electrical and Information Engineering} \\
\textit{University of Ruhuna}\\
Galle, Sri Lanka \\
rathnayaka\_rmkd\_e23@engug.ruh.ac.lk}
\and
\IEEEauthorblockN{Dheera Warnakulasuriya}
\IEEEauthorblockA{\textit{Dept. of Electrical and Information Engineering} \\
\textit{University of Ruhuna}\\
Galle, Sri Lanka \\
warnakulasuriya\_fds\_e23@engug.ruh.ac.lk}
}

\IEEEaftertitletext{\vspace{-0.6\baselineskip}}
\AddToHookNext{shipout/foreground}{\put(0.625in,-10.12in){\parbox[t]{7.25in}{\scriptsize
\copyright~2026 IEEE. Personal use of this material is permitted. Permission from IEEE must be obtained for all other uses, in any current or future media, including reprinting/republishing this material for advertising or promotional purposes, creating new collective works, for resale or redistribution to servers or lists, or reuse of any copyrighted component of this work in other works. Accepted version. Presented at BuildSEC 2026.}}}

\maketitle

\begin{abstract}
Software vulnerability detection at function level remains a high-value
but unreliable target for deep learning, and large language models that
improve accuracy are often too costly or too slow for CI/CD pipelines,
on-premise audits, or regulated environments. We fine-tune four
sub-2B-parameter, general-purpose instruction-tuned small language models
(SLMs) -- Qwen2.5-1.5B-Instruct, Gemma-2-2B-it, Llama-3.2-1B-Instruct, and
SmolLM2-1.7B-Instruct -- with a single LoRA adapter each on a CWE-enriched
C/C++ corpus derived from DiverseVul, and evaluate every model before and
after fine-tuning on the same fixed 200-sample held-out test set. We
report two complementary views of quality: a label-based view (a
regex-derived vulnerable/safe verdict, precision/recall/F1, and exact-match
accuracy on the predicted CWE identifier) and a semantic-similarity view
(mean cosine similarity between Sentence-BERT embeddings of the generated
and reference response, and BERTScore~$F_1$). Averaged across the four
models, LoRA fine-tuning raises classification accuracy by 15.4
percentage points over the parseable subsets (from 6.8\% to 63.6\% when
all 200 items are scored and unparseable outputs count as wrong), mean
cosine similarity from 0.523 to 0.785, and mean BERTScore~$F_1$ from 0.816
to 0.937; CWE exact-match accuracy rises from 0.0\% to an average of
25.75\%, topping out at 40.0\% for the best model, Gemma-2-2B-it. A
trivial always-vulnerable predictor reaches $F_1$ 0.697 (accuracy 53.5\%)
on the same items; no fine-tuned model exceeds this $F_1$, although three
of four clearly exceed its accuracy and precision. We additionally
evaluate GPT-4o-mini under the same 200-sample protocol as an external,
non-fine-tuned reference point: it attains the highest coarse
vulnerable/safe F1 (0.7229) among the fine-tuned and reference
conditions, but a CWE exact-match accuracy of only 8.5\% and lower
semantic similarity to the reference template than any of the four
fine-tuned SLMs. We report this comparison honestly: labels for the
pre-fine-tuning condition were extractable from only 6--50 of 200
responses per model, the LoRA-fine-tuned models were sampled rather than
greedy-decoded, and our 200-sample test draw is not a PrimeVul-style
chronological split, so these numbers describe relative responsiveness to
a shared fine-tuning recipe under this protocol rather than
deployment-grade detection accuracy.
\end{abstract}


\section{Introduction}
Organizations spend billions of dollars annually on software
vulnerabilities, but detecting them in source code is still an open
subject. Static analysis methods have significant false-positive rates
and manual review does not scale with modern release pace. Deep learning
detectors trained on commits labelled by CWE class provided a partial fix
\cite{b3,b4}, but two recent benchmark studies showed the brittleness of
that claim. PrimeVul shows that a 7B code language model achieving
68.26\% F1 on BigVul drops to 3.09\% F1 on a deduplicated chronologically
split C/C++ benchmark \cite{b1}. In prior work, DiverseVul examined eleven
architectures in four model families and found that ``deep learning is
still not ready for vulnerability detection,'' given significant
false-positive rates and poor cross-project generalization \cite{b2}.
Large language models such as GPT-4 raise the ceiling on detection
accuracy, but their cost, latency, and data-governance limits are out of
scope for many CI/CD pipelines, on-premise audits, and regulated
environments.

Small language models (SLMs) of less than about 2B parameters offer a
distinct trade-off: they can be fit on a single consumer GPU, are cheaper
to run than multi-billion-parameter models (we do not measure inference
latency in this study), and can be hosted on private infrastructure. The
open question is whether parameter-efficient fine-tuning can push
general-purpose SLMs toward useful, consistently-formatted CWE-aware
output, and whether all SLMs respond equally to the same fine-tuning
recipe.

We consider three research questions. (RQ1) Among four sub-2B,
general-purpose instruction-tuned SLMs fine-tuned with an identical LoRA
recipe on the same CWE-aware detection task, which responds best? (RQ2)
How much of the gain from fine-tuning comes from teaching the model to
\emph{emit a parseable, template-conformant answer} versus from improving
the underlying vulnerable/safe judgment itself? (RQ3) How does a
fine-tuned sub-2B open SLM compare to an off-the-shelf, non-fine-tuned
closed model (GPT-4o-mini) on the same protocol?

Our contributions are threefold. First, we fine-tune four general-purpose
instruction-tuned SLMs (1B--2B parameters) with an identical LoRA recipe on
a single CWE-aware detection task, evaluating every model on the exact
same 200-conversation held-out test set before and after fine-tuning;
to our knowledge, prior SLM studies vary the model and the recipe
together, so this same-recipe, same-items comparison of general-purpose
sub-2B backbones is new. Second, we report both a label-based view
(regex-extracted vulnerable/safe verdict with precision/recall/F1, and CWE
exact-match accuracy) and a threshold-free semantic-similarity view
(Sentence-BERT cosine similarity and BERTScore~$F_1$), and show that these
two views tell different but complementary stories about what fine-tuning
actually changes. Third, we describe the comparison honestly, including
the small labeled-sample counts available before fine-tuning, a trivial
always-vulnerable baseline, all-item scores with 95\% confidence
intervals, the use of sampling rather than greedy decoding, and a random
rather than chronological test split, so the results are interpretable as
relative rather than absolute statements.

\section{Related Work}

\subsection{Foundational Encoder SLMs}
Early neural vulnerability detectors reused pre-trained code encoders.
CodeBERT \cite{b3} established a bimodal pretraining objective over
programming and natural languages, and GraphCodeBERT \cite{b4} further
extended it with data-flow-aware pretraining tasks. They are fine-tuned
using datasets such as BigVul and Devign, and these encoder-only models
regard vulnerability detection as a binary or multi-class classification
problem over a single \texttt{[CLS]} vector. They remain intriguing due
to their tiny footprint (110M--350M parameters) and steady training
behavior, but do not produce explanations and have been shown to be very
sensitive to dataset noise and duplication \cite{b1}. Later work exchanged
the encoder for code-specific decoder backbones while retaining a
classification or generation head, a regime our study addresses.

\subsection{Modern Decoder SLMs for Vulnerability Detection}
Several recent systems tune small-to-medium sized decoder LLMs for
CWE-aware detection and explanation. VulLLM \cite{b5} formulates
vulnerability detection as multi-task instruction fine-tuning, combining
classification and explanation objectives to improve generalization on
unseen CWEs. SecureQwen \cite{b6} fine-tunes a 7B Qwen decoder with a
64K-token context window to scan large Python codebases for 14 CWE types.
R2Vul \cite{b7} distills structured reasoning from a teacher LLM into
small code LLMs using reinforcement learning from AI feedback (RLAIF),
achieving up to 95\% vulnerability recall on a manually labeled external
test set. A December 2025 paper on \texttt{Llama-3.1-8B} proposes
``Double Fine-tuning,'' first on a general code corpus and then on a
vulnerability dataset, achieving 0.97 F1 on BigVul but, as with PrimeVul,
much weaker results on the harder split \cite{b8}. These works show that
decoder SLMs benefit from instruction-style fine-tuning, but do not show
which sub-2B general-purpose base models respond best to a shared LoRA
recipe on the same task. This is the gap we address.

\subsection{PEFT Methods and Existing Surveys}
Almost all of the above results are achieved by parameter-efficient
fine-tuning. LoRA \cite{b9} injects trainable low-rank matrices into
frozen transformer weights, reducing trainable parameters by roughly four
orders of magnitude. QLoRA \cite{b10} introduces 4-bit base-model
quantization, allowing multi-billion parameter models to be fine-tuned on
a single consumer GPU; we adopt this recipe throughout (4-bit base
weights with a LoRA adapter). ORPO \cite{b11} merges fine-tuning and
preference alignment into a single step by incorporating an odds-ratio
penalty during SFT, removing the need for a reference model; we do not use
ORPO here but note it as a natural extension. Two recent surveys on the
broader landscape -- Kaniewski et al. \cite{b12} systematically review 263
LLM-based vulnerability detection studies (2020--2025), and Tihanyi et al.
\cite{b13} survey formal methods, LLM-based analysis, and hybrid
approaches. Our paper is a focused empirical complement to these broad
reviews, not another taxonomy.

\subsection{SLMs and CWE-Aware Detection}
A small but growing line of work explicitly targets CWE-aware detection
with sub-billion to 3B SLMs. Bappy et al. \cite{b17} fine-tune a 350M
CodeGen model on a 500-example Python CWE corpus and report roughly 99\%
test accuracy on a held-out set, but the small dataset and single-language
scope limit the generalization claim. These studies collectively suggest
that the practical accuracy of SLM-based vulnerability detectors depends
strongly on the output formulation and the sampling strategy used at test
time. Our work holds the fine-tuning recipe fixed across four models and
explicitly separates the effect of \emph{format compliance} from the
effect on the underlying judgment, as far as our label-based metrics
allow (Section~\ref{sec:discussion}).

\section{Dataset}
We train and evaluate on the \texttt{Code-Vulnerability-Balanced}
dataset~\cite{b18}, a CWE-augmented C/C++ corpus constructed from
DiverseVul~\cite{b2} and the MITRE CWE database. The source
dataset~\cite{b19} is derived from DiverseVul, which contains 18,945
vulnerable and 330,492 non-vulnerable functions drawn from 7,514
vulnerability-fixing commits spanning 150 CWEs~\cite{b2}; CWE labels in
DiverseVul are assigned per commit, so non-vulnerable (patched or
unchanged) functions carry the CWE label of the commit they come from.
Following deduplication, validation of the \texttt{cwe\_details} field,
and conversion to the ShareGPT/FineTome conversation format, the cleaned
release has about 260,000 conversations. The Balanced version undersamples
the majority class to a 50/50 split between vulnerable and patched-safe
samples (14,609 per class), then shuffles with seed 42, resulting in
29,218 conversations. Each conversation has two turns: a human turn with
an instruction and a fenced C/C++ code block, and an assistant turn with a
structured vulnerability analysis containing CWE ID, type, severity,
category, affected languages, description, potential impact, and
recommendation. Every reference answer, including those of patched-safe
samples, contains a \texttt{**CWE ID**:} field holding the commit-level
CWE label.

We use the dataset's native 90/10 train/test split, giving 26,296 training
and 2,922 test conversations. For evaluation, we use the \emph{first 200
conversations} of the (already seed-42-shuffled) test split, in the same
fixed order, for every model and every condition (before fine-tuning,
after fine-tuning, and the GPT-4o-mini reference run). Because this draw
is positional rather than re-sampled per model, all reported conditions
are compared on exactly the same 200 held-out conversations, none of
which are seen during training. These 200 items contain 107 vulnerable
and 93 patched-safe references (53.5\%/46.5\%); vulnerable is therefore
also the majority class. The split is random at function level and is
not grouped by commit or project (see Section~\ref{sec:discussion}).

\section{Methodology}\label{sec:methodology}

\subsection{Models}
We fine-tune four publicly released, general-purpose instruction-tuned
SLMs: Qwen2.5-1.5B-Instruct, Gemma-2-2B-it, Llama-3.2-1B-Instruct, and
SmolLM2-1.7B-Instruct. Four code-pretrained SLMs of similar size
(Qwen2.5-Coder-1.5B-Instruct, DeepSeek-Coder-1.3B-Instruct, CodeGemma-2B,
and StarCoder2-3B) were used as fixed baseline references in earlier
zero-shot screening for this project and are deliberately excluded from
the LoRA fine-tuning step reported here; extending this fine-tuning
comparison to code-pretrained backbones is future work (see
Limitations).

\subsection{Per-Model Pipeline}
For each of the four models we run an identical pipeline: (1) load the
base model with 4-bit (NF4) quantization; (2) evaluate the base model,
before any adapter is attached, on the 200-sample test set
(``before\_finetune''); (3) attach a LoRA adapter and fine-tune on the
26,296-conversation train split (the 2,922 test conversations are held
out and never seen); (4) evaluate the fine-tuned model on the same
200-sample test set (``after\_finetune''). Both evaluation passes use the
same prompt template -- the native human turn from the dataset, verbatim,
with no additional system prompt, chain-of-thought scaffold, or few-shot
exemplars -- so that any difference between conditions reflects the
adapter rather than test-time prompt engineering.

\subsection{LoRA Fine-Tuning Configuration}
Fine-tuning uses the Unsloth framework~\cite{b16}. Table~\ref{tab:lora}
lists the exact configuration used for all four models. The adapter
targets both the attention projections ($q$, $k$, $v$, $o$) and the MLP
projections (gate, up, down) of every transformer block. Training and
evaluation were run on an NVIDIA GeForce RTX~5090 (32,607~MiB VRAM),
driver 595.71.05, CUDA 13.2, with 32~GB system RAM.

\begin{table}[H]
\vspace{-0.5em}
\caption{Shared LoRA Fine-Tuning Configuration}
\label{tab:lora}
\centering
\scriptsize
\setlength{\tabcolsep}{3pt}
\renewcommand{\arraystretch}{0.95}
\begin{tabular}{|p{0.36\columnwidth}|p{0.52\columnwidth}|}
\hline
\textbf{Parameter} & \textbf{Value} \\
\hline
Adapter type & LoRA on a 4-bit (NF4) quantized base \\
\hline
Rank ($r$) & 16 \\
\hline
Alpha ($\alpha$) & 16 \\
\hline
Dropout & 0 \\
\hline
Target modules & \texttt{q\_proj}, \texttt{k\_proj}, \texttt{v\_proj}, \texttt{o\_proj}, \texttt{gate\_proj}, \texttt{up\_proj}, \texttt{down\_proj} \\
\hline
Optimizer & AdamW, 8-bit (bitsandbytes) \\
\hline
Learning rate & $2\times10^{-4}$, linear schedule \\
\hline
Warmup & 10 steps \\
\hline
Batch size & 2 $\times$ 4 grad.\ accum.\ (effective 8) \\
\hline
Epochs & 3 \\
\hline
Precision & \texttt{bfloat16} \\
\hline
Max sequence length & 2,048 tokens \\
\hline
Random seed & 3407 \\
\hline
Framework & Unsloth \cite{b16} \\
\hline
\end{tabular}
\vspace{-0.5em}
\end{table}

\subsection{Evaluation Protocol}\label{subsec:evaluation}
Responses are generated with sampling (temperature 1.0, top-$p$ 0.95,
top-$k$ 64) rather than greedy decoding, so the numbers below reflect a
single sampled generation per test item and carry unmeasured run-to-run
variance; we did not repeat generation across seeds in this study (see
Limitations).

We report two complementary sets of metrics.

\emph{Label-based metrics.} A multi-tier regex extractor searches each
generated response, in priority order, for an explicit
\texttt{**Vulnerable**}/\texttt{**Safe**} marker, a verdict sentence
(``this code is vulnerable/safe''), a conclusion-section verdict, or a
keyword-majority fallback, and analogously extracts a
\texttt{**CWE ID**:} field. Classification accuracy, precision, recall,
and $F_1$ (positive class = vulnerable) are computed only over the subset
of the 200 test items for which \emph{both} the reference and the
prediction yield an extractable label; we report this labeled-sample
count alongside every accuracy figure because it varies substantially by
condition (Section~\ref{sec:results}). CWE exact-match accuracy compares
the extracted predicted CWE identifier against the reference's, over test
items where the reference contains a \texttt{**CWE ID**:} field (200 of
200 in every condition, since the ground truth is always structured this
way). Because patched-safe references also carry the commit-level CWE
label, CWE exact-match measures agreement with the CWE category
associated with the function, independently of the vulnerable/safe
verdict; for a patched-safe item it rewards naming the weakness class the
patch addresses, not detecting a vulnerability.

\emph{All-item scores, trivial baseline, and uncertainty.} Because the
labeled subsets differ in size, we also score every condition over all
200 items, counting an unparseable output as a wrong label (a false
negative if the reference is vulnerable, a false positive if it is safe).
As trivial baselines we report an always-vulnerable predictor, which on
this test set coincides with the majority-class predictor. For the
all-item scores we give 95\% confidence intervals: Wilson intervals for
accuracy and percentile bootstrap intervals (10,000 resamples of the 200
items) for $F_1$. These intervals quantify uncertainty due to the finite
200-item test set only; they do not capture generation-sampling variance,
which remains unmeasured.

\emph{Semantic-similarity metrics.} Mean cosine similarity is computed
between Sentence-BERT~\cite{b14} (\texttt{all-MiniLM-L6-v2}) embeddings of
the generated response and the reference response. BERTScore~$F_1$
\cite{b15} (English, default \texttt{roberta-large} backbone, not
rescaled with a baseline) is reported as a second, threshold-free semantic
measure. Unlike the label-based metrics, both are computed over all 200
test items regardless of whether a discrete label could be parsed.

\emph{External reference.} We additionally evaluate GPT-4o-mini
\cite{b20} on the identical 200-item test set, using the OpenAI API with
temperature 0 and a 512-token generation limit, without any fine-tuning,
as an external, closed-model reference point under the same label- and
similarity-based metrics. GPT-4o-mini receives the same native prompt as
the SLMs, without the output template, and its deterministic decoding
differs from the SLMs' sampling; the comparison is therefore not fully
matched (Section~\ref{sec:discussion}).

\section{Results}\label{sec:results}

\subsection{Classification-Based Results}
Table~\ref{tab:classification} reports label-based results for all four
models before and after LoRA fine-tuning, plus the GPT-4o-mini reference
and the always-vulnerable baseline. The \emph{$N_{lab}$} column is the
number of the 200 test items (out of 200) for which both reference and
prediction yielded an extractable vulnerable/safe label; the last two
columns score all 200 items as described in
Section~\ref{subsec:evaluation}.

\begin{table*}[t]
\caption{Label-Based Results: Vulnerable/Safe Classification ($N=200$ per condition). Acc./Prec./Rec./$F_1$ are over the $N_{lab}$ parseable items; Acc$_{200}$ and $F_{1,200}$ are over all 200 items with unparseable outputs counted as wrong, with 95\% CIs.}
\label{tab:classification}
\centering
\footnotesize
\setlength{\tabcolsep}{3pt}
\renewcommand{\arraystretch}{1.08}
\begin{tabular}{|l|l|r|r|r|r|r|l|l|}
\hline
\textbf{Model} & \textbf{Condition} & \textbf{$N_{lab}$} & \textbf{Acc.\ (\%)} & \textbf{Prec.} & \textbf{Rec.} & \textbf{$F_1$} & \textbf{Acc$_{200}$ (\%) [95\% CI]} & \textbf{$F_{1,200}$ [95\% CI]} \\
\hline
Qwen2.5-1.5B-Instruct & Before fine-tuning & 6 & 50.00 & 0.6000 & 0.7500 & 0.6667 & 1.5 [0.5, 4.3] & 0.030 [0.000, 0.068] \\
\hline
Qwen2.5-1.5B-Instruct & After fine-tuning & 200 & 63.00 & 0.6897 & 0.5607 & 0.6186 & 63.0 [56.1, 69.4] & 0.619 [0.535, 0.695] \\
\hline
Gemma-2-2B-it & Before fine-tuning & 35 & 57.14 & 0.5714 & 1.0000 & 0.7273 & 10.0 [6.6, 14.9] & 0.182 [0.113, 0.253] \\
\hline
Gemma-2-2B-it & After fine-tuning & 199 & 71.36 & 0.8101 & 0.6038 & 0.6919 & 71.0 [64.4, 76.8] & 0.688 [0.607, 0.761] \\
\hline
Llama-3.2-1B-Instruct & Before fine-tuning & 14 & 35.71 & 0.3571 & 1.0000 & 0.5263 & 2.5 [1.1, 5.7] & 0.049 [0.010, 0.095] \\
\hline
Llama-3.2-1B-Instruct & After fine-tuning & 196 & 55.10 & 0.6000 & 0.4857 & 0.5368 & 54.0 [47.1, 60.8] & 0.526 [0.437, 0.608] \\
\hline
SmolLM2-1.7B-Instruct & Before fine-tuning & 50 & 52.00 & 0.5106 & 0.9600 & 0.6667 & 13.0 [9.0, 18.4] & 0.216 [0.142, 0.288] \\
\hline
SmolLM2-1.7B-Instruct & After fine-tuning & 198 & 67.17 & 0.7222 & 0.6190 & 0.6667 & 66.5 [59.7, 72.7] & 0.660 [0.580, 0.734] \\
\hline
GPT-4o-mini (reference, no FT) & Zero-shot & 180 & 61.67 & 0.5769 & 0.9677 & 0.7229 & 55.5 [48.6, 62.2] & 0.669 [0.600, 0.731] \\
\hline
Always-vulnerable (trivial) & -- & 200 & 53.50 & 0.5350 & 1.0000 & 0.6971 & 53.5 & 0.697 \\
\hline
\end{tabular}
\end{table*}

For CWE exact-match accuracy, all four models score \textbf{0.0\%} before
fine-tuning, and 26.0\% (Qwen2.5-1.5B), 40.0\% (Gemma-2-2B-it), 15.0\%
(Llama-3.2-1B), and 22.0\% (SmolLM2-1.7B) after fine-tuning. GPT-4o-mini
scores 8.5\%. We read the uniform 0.0\% pre-fine-tuning CWE score with
caution: it reflects that our extractor looks specifically for a literal
\texttt{**CWE ID**:} markdown field, which zero-shot base models simply do
not produce, not that base models never mention the correct CWE anywhere
in a free-form answer.

The pre-fine-tuning labeled-sample counts ($N_{lab}$: 6, 35, 14, 50 out of
200) are small and uneven across models, so the ``before'' accuracy,
precision, and recall figures in Table~\ref{tab:classification} carry wide
uncertainty and should be read as indicative, not precise. What is more
robust is the pattern itself: after fine-tuning, $N_{lab}$ jumps to
essentially the full 200 for every model (196--200), showing that LoRA
fine-tuning's first and most reliable effect is teaching the model to
answer in the dataset's structured template -- a prerequisite for any of
these automatic metrics to be measurable at all, independent of whether
the underlying judgment improves. The two accuracy views make this
explicit: over the parseable subsets, mean accuracy rises by 15.4 points
(48.7\% to 64.2\%), but these subsets are not comparable across
conditions; over all 200 items it rises from 6.8\% to 63.6\%, a gain that
is dominated by format compliance.

Where a pre-fine-tuning label was extractable, recall was very high
(0.75--1.00) and precision comparatively low (0.36--0.60), consistent with
small-sample base models defaulting toward ``vulnerable'' when forced to
commit to a label. After fine-tuning, precision rises for every model
(by 0.09--0.24) while recall falls (by 0.19--0.51); $F_1$ is roughly flat
or mixed (Llama-3.2-1B and SmolLM2-1.7B tie or slightly improve; Qwen2.5-1.5B
and Gemma-2-2B-it decline slightly). This is consistent with fine-tuning
producing a more conservative, better-calibrated classifier at the cost of
some recall, though the small pre-fine-tuning sample sizes limit how much
weight this comparison can bear.

\emph{Trivial baseline.} Because vulnerable is the majority class (107 of
200), an always-vulnerable predictor reaches accuracy 53.5\%, precision
0.535, and $F_1$ 0.697. No fine-tuned model exceeds this $F_1$
(0.526--0.688 over all 200 items; Gemma-2-2B-it's interval includes it),
so on $F_1$ alone fine-tuning does not beat the trivial rule. Fine-tuning
does beat it on accuracy and precision: the 95\% accuracy intervals of
Gemma-2-2B-it, SmolLM2-1.7B, and Qwen2.5-1.5B lie entirely above 53.5\%,
whereas Llama-3.2-1B (54.0\%) is indistinguishable from it. GPT-4o-mini's
recall of 0.97 indicates near-always-vulnerable behavior; its parseable
subset $F_1$ (0.7229) is only slightly above the trivial value, and over
all 200 items (0.669) it falls below it. We note also that
Gemma-2-2B-it's pre-fine-tuning $F_1$ (0.7273) is numerically higher still,
but rests on only 35 parseable items with recall 1.0, i.e., the same
always-vulnerable behavior on a small subset.

\subsection{Semantic-Similarity Results}
Table~\ref{tab:similarity} reports mean cosine similarity and mean
BERTScore~$F_1$ for all conditions, computed over the full 200-item test
set regardless of label extractability, along with training cost for the
fine-tuned conditions.

\begin{table*}[t]
\caption{Semantic Similarity and Training Cost ($N=200$ per condition)}
\label{tab:similarity}
\centering
\footnotesize
\setlength{\tabcolsep}{5pt}
\renewcommand{\arraystretch}{1.08}
\begin{tabular}{|l|l|r|r|r|r|r|}
\hline
\textbf{Model} & \textbf{Condition} & \textbf{Cosine} & \textbf{BERT-$F_1$} & \textbf{Train time} & \textbf{Final loss} & \textbf{Peak VRAM} \\
\hline
Qwen2.5-1.5B-Instruct & Before fine-tuning & 0.4956 & 0.8147 & -- & -- & -- \\
\hline
Qwen2.5-1.5B-Instruct & After fine-tuning & 0.8189 & 0.9480 & 2h 28m & 0.5844 & 8.89 GB \\
\hline
Gemma-2-2B-it & Before fine-tuning & 0.5602 & 0.8227 & -- & -- & -- \\
\hline
Gemma-2-2B-it & After fine-tuning & 0.8425 & 0.9533 & 5h 33m & 0.4700 & 13.00 GB \\
\hline
Llama-3.2-1B-Instruct & Before fine-tuning & 0.4967 & 0.8150 & -- & -- & -- \\
\hline
Llama-3.2-1B-Instruct & After fine-tuning & 0.6785 & 0.9054 & 2h 47m & 0.7197 & 8.29 GB \\
\hline
SmolLM2-1.7B-Instruct & Before fine-tuning & 0.5395 & 0.8102 & -- & -- & -- \\
\hline
SmolLM2-1.7B-Instruct & After fine-tuning & 0.7993 & 0.9428 & 3h 55m & 0.6221 & 14.23 GB \\
\hline
GPT-4o-mini (reference, no FT) & Zero-shot & 0.5673 & 0.8404 & -- & -- & -- \\
\hline
\end{tabular}
\end{table*}

On both semantic measures, \texttt{Gemma-2-2B-it} is the strongest model
after fine-tuning, with the highest cosine similarity (0.8425) and
BERTScore~$F_1$ (0.9533) of any condition we report, at the cost of the
longest training time (5h 33m, roughly 1.4--2.3$\times$ the other three
models) and the second-highest peak VRAM (13.0~GB, after SmolLM2-1.7B's
14.23~GB). Averaged across the four models, fine-tuning raises mean cosine
similarity from 0.523 to 0.785 (+0.262) and mean BERTScore~$F_1$ from
0.816 to 0.937 (+0.122); mean classification accuracy over the labeled
subsets rises by 15.4 percentage points (by 56.9 points over all 200
items). Every one of the four fine-tuned SLMs ends up with higher cosine
similarity and BERTScore~$F_1$ to the reference template than the
non-fine-tuned GPT-4o-mini reference (cosine 0.567, BERTScore~$F_1$
0.840), even though GPT-4o-mini has the highest $F_1$ on the coarse
vulnerable/safe judgment among the fine-tuned and reference conditions
(Table~\ref{tab:classification}). We read this as largely a
template-matching effect: fine-tuning teaches a small model the dataset's
exact structured answer format (which is what both similarity metrics and
the CWE-ID extractor reward), while GPT-4o-mini's fluent but
differently-formatted zero-shot answer scores well on the coarse label but
not on structural similarity to the reference -- not necessarily evidence
that the fine-tuned SLMs reason about the underlying vulnerability better
than GPT-4o-mini does.

\subsection{Model Ranking (RQ1)}
Across both views, \texttt{Gemma-2-2B-it} is the best-performing model
after fine-tuning on every metric except recall, where SmolLM2-1.7B is
higher (0.6190 vs.\ 0.6038): highest classification accuracy (71.36\%),
highest precision (0.8101), highest CWE exact-match accuracy (40.0\%),
highest cosine similarity (0.8425), and highest BERTScore~$F_1$ (0.9533).
\texttt{SmolLM2-1.7B-Instruct} is a consistent second on most metrics
(67.17\% accuracy, 0.6667 $F_1$, 22.0\% CWE exact-match), narrowly ahead
of \texttt{Qwen2.5-1.5B-Instruct} (63.00\% accuracy, 0.6186 $F_1$, but a
slightly higher 26.0\% CWE exact-match than SmolLM2).
\texttt{Llama-3.2-1B-Instruct}, the smallest model in the panel, is
weakest on every metric after fine-tuning (55.10\% accuracy, 0.5368
$F_1$, 15.0\% CWE exact-match, 0.6785 cosine), consistent with its lower
parameter count. The all-item intervals in Table~\ref{tab:classification}
overlap for the top three models, so the ordering among Gemma-2-2B-it,
SmolLM2-1.7B, and Qwen2.5-1.5B on accuracy is not statistically resolved
on 200 items.

\section{Discussion and Limitations}\label{sec:discussion}
Our results support three qualified conclusions. First (RQ1), among the
four general-purpose SLMs tested, \texttt{Gemma-2-2B-it} responds best to
this LoRA recipe on every metric we report except recall, though it is
also the longest to train. Second (RQ2), a substantial part of what LoRA
fine-tuning buys here is \emph{format compliance}: the jump in
labeled-sample coverage from 6--50/200 to 196--200/200, and the fact that
CWE exact-match accuracy moves from exactly 0.0\% to 15--40\%, is at least
partly attributable to the fine-tuned model learning to emit the dataset's
exact structured template rather than to a change in the model's
underlying vulnerability judgment; the precision/recall shift (higher
precision, lower recall) and above-trivial accuracy for three of four
models are a smaller, separate signal that the judgment itself also
changes. We do not, however, isolate the two effects experimentally: we
did not evaluate base models (or GPT-4o-mini) prompted with the output
template, which would be the direct control, so this decomposition is an
interpretation of the label-based evidence rather than a measurement.
Third (RQ3), a non-fine-tuned closed model (GPT-4o-mini) is competitive
on the coarse vulnerable/safe judgment but clearly behind all four
fine-tuned open SLMs on CWE identification and on similarity to the
reference template, which is the outcome one would expect from
fine-tuning on this specific dataset's format rather than strong evidence
about either model's general vulnerability-detection ability.

Several limitations bound how far these numbers generalize. (1)
\emph{Small, uneven pre-fine-tuning label counts.} Before fine-tuning,
only 6--50 of 200 responses per model yielded a parseable vulnerable/safe
label, so the ``before'' rows of Table~\ref{tab:classification} are
high-variance estimates, not precise baselines. (2) \emph{Sampling, not
greedy decoding.} All four SLM conditions used temperature-1.0 sampling
with top-$p$/top-$k$ truncation, and we report a single generation pass
per item; repeating generation would likely shift every number by some
amount we have not measured. The confidence intervals we report cover
test-set sampling only. (3) \emph{Regex label/CWE extraction is
imperfect.} The multi-tier extractor is a heuristic over free-form text
and both under- and over-parses in ways we have not separately audited by
hand; similarity metrics likewise reward template conformance rather than
detection ability. (4) \emph{Scope and baselines.} We fine-tune only the
four general-purpose instruction-tuned SLMs; the four code-pretrained SLMs
used as fixed references elsewhere in this project were not fine-tuned
here, so we cannot directly compare code-pretrained versus general-purpose
responses to \emph{this} fine-tuning recipe, and we do not compare
against established vulnerability detectors. (5) \emph{Split and sample
size.} Our 200-item test set is a fixed positional draw from a randomly
shuffled split, not a PrimeVul-style chronological, deduplicated split,
and no hyperparameter sweep was run per model, so we cannot rule out that
a different learning rate, rank, or epoch count would change the ranking
in Section~\ref{sec:results}. (6) \emph{Possible leakage.} Because the
split is random at function level rather than grouped by commit or
project, functions from the same commit or project -- including the
vulnerable and patched versions of the same function -- may fall on both
sides of the split; we have not measured this overlap, so some leakage
cannot be ruled out. (7) \emph{Unmatched GPT-4o-mini comparison.}
GPT-4o-mini was not shown the output template and was decoded at
temperature 0 while the SLMs were sampled. We report these numbers as a
same-recipe, same-protocol comparison across four SLMs, not as an
estimate of deployment-grade detection accuracy.

\section{Conclusion}
We fine-tuned four sub-2B general-purpose instruction-tuned SLMs with an
identical LoRA recipe on a CWE-aware C/C++ vulnerability dataset and
evaluated all four, before and after fine-tuning, on the same 200-item
held-out test set under both a label-based and a semantic-similarity
protocol. \texttt{Gemma-2-2B-it} is the strongest responder to this
recipe on every metric except recall, while \texttt{Llama-3.2-1B-Instruct}
is weakest. Fine-tuning's most robust effect is teaching models to emit
the dataset's structured answer format, which drives most of the gain on
our similarity-based metrics and enables CWE exact-match scoring that was
impossible zero-shot; the smaller, separate shift toward higher precision
and lower recall suggests fine-tuning also changes the underlying
judgment, though our small pre-fine-tuning label counts limit how much
weight that comparison can bear, and no fine-tuned model exceeds the
$F_1$ of a trivial always-vulnerable predictor. Against a non-fine-tuned
closed reference (GPT-4o-mini), the fine-tuned open SLMs are more
template-consistent and better at CWE identification, while GPT-4o-mini
remains competitive on the coarse vulnerable/safe judgment. Future work
should extend this comparison to code-pretrained SLMs and established
detectors, add template-prompted base-model and GPT-4o-mini baselines to
isolate format compliance from judgment, repeat generation across seeds
(or use greedy decoding) to quantify sampling variance, and move to a
larger, deduplicated test set split chronologically and grouped by commit
or project to obtain a deployment-grade estimate of detection accuracy.

\end{document}